\documentclass[aps,prl,reprint,superscriptaddress,nofootinbib,amsmath,amssymb]{revtex4-2}
\usepackage{amsmath,amssymb}
\usepackage{graphicx}
\usepackage{booktabs}
\usepackage{siunitx}
\usepackage{xcolor}
\usepackage{float}
\usepackage[colorlinks=true,linkcolor=blue,citecolor=blue,urlcolor=blue]{hyperref}

\graphicspath{{./}{figures/}{figs/}}
\newcommand{\Enu}{E_\nu}
\newcommand{\Tlo}{T_\mathrm{lo}}
\newcommand{\Thi}{T_\mathrm{hi}}

\newcommand{\Tmax}{T_\mathrm{max}}

\newcommand{\Rn}{R_n}
\newcommand{\RW}{R_W}
\newcommand{\rEp}{r_{E,p}}
\newcommand{\rEnsq}{\langle r_{E,n}^2\rangle}
\newcommand{\dd}{\mathrm{d}}
\newcommand{\Trec}{T_\mathrm{rec}}
\newcommand{\Emin}{E_{\nu}^\mathrm{min}}
\newcommand{\runin}[1]{\textit{#1}---}

\begin{document}

\title{CEvNS in GeV-scale neutrino beams}
\author{Kate Scholberg}
\affiliation{Department of Physics, Duke University, Durham, NC 27708 USA}
\date{\today}

\begin{abstract}
Coherent elastic neutrino-nucleus scattering (CEvNS) has been observed for neutrino energies up to $\sim$52~MeV from pion decay-at-rest sources, in a momentum-transfer $q$ regime for which form-factor uncertainties are small.  For energies $\gtrsim 100$~MeV, the CEvNS recoil spectrum exhibits structure that contains information on neutron spatial distributions. Although CEvNS rates in this regime are suppressed, for realistic GeV-scale beams there may be sufficient statistics to observe the patterns.  Furthermore, in the lower $q$ regime, CEvNS can provide beam flux normalization constraints.

\end{abstract}

\maketitle

\label{sec:intro}%
\runin{Introduction}Coherent elastic neutrino-nucleus scattering (CEvNS) is the scattering of a neutrino off a nucleus that leaves the target intact~\cite{Freedman:1974}.  It has been measured by the COHERENT collaboration using neutrinos with energies up to $\sim$52~MeV from pion decay at rest ($\pi$DAR)~\cite{COHERENT:2017,COHERENT:2020iec,COHERENT:2021xmm,COHERENT:2026yje}.  CEvNS has now also been measured with reactor neutrinos~\cite{Ackermann:2025obx} and solar neutrinos~\cite{XENON:2024ijk,PandaX:2024muv,LZ:2025igz} at lower energies.  The approximate CEvNS differential cross section is 

\begin{align}
\frac{\dd\sigma}{\dd T}
  &= \frac{G_F^2 M}{4\pi}\, Q_W^2\, F_W^2(q)
     \biggl(1 - \frac{T}{\Enu} - \frac{M T}{2\Enu^2}\biggr),
  \label{eq:xs} \\
q^2 &= 2MT + T^2 ,
  \label{eq:q}
\end{align}

where $T$ is the nuclear recoil energy, $M$ is the nuclear target mass, $\Enu$ is the neutrino energy, $G_F$ is the Fermi constant, and $Q_W$ is the weak nuclear charge.    The weak form factor $F_W(q)$, where $q$ is the momentum transfer, represents the non-point-like-ness of the weak-charge distribution.  The form factor suppresses the CEvNS rate at higher $q$.  The total CEvNS cross section increases with neutrino energy, but plateaus at energies such that $q$ is likely to violate the coherence condition $qR\ll 1$, where $R$ is the size of the nucleus.  At these energies, scattering off individual nucleons becomes more likely, and inelastic interactions tend to dominate.

CEvNS experiments so far have used neutrinos in the few tens of MeV or lower regime, where CEvNS is the dominant cross section.  In the higher energy regime, inelastic interactions not only dominate, but tend to create final-state products for which the energy deposition is a significant fraction of $\Enu$, in contrast to CEvNS, for which the maximum recoil energy is $\Tmax = \frac{2\Enu^2}{M + 2\Enu}$.
Here we point out that while CEvNS rates do saturate at higher neutrino energy, they do not vanish.   Higher energy beams such as those in operation or under construction for short-baseline and long-baseline oscillation experiments (e.g., NuMI~\cite{Adamson:2015dkw}, the Booster Neutrino Beam (BNB)~\cite{MiniBooNE:2008hfu}, T2K/Hyper-K~\cite{T2K:2012bge,Hyper-Kamiokande:2018ofw}, and  LBNF~\cite{DUNE:2020ypp,DUNE:2021tad}) will still produce CEvNS recoils.\footnote{We note a proposal to use the BNB~\cite{Brice:2013fwa} for CEvNS with off-axis $\pi$DAR neutrinos.}  Furthermore, the tail of the CEvNS recoil spectrum, inaccessible with lower energy neutrinos, is sensitive to details of nuclear structure.  Although selection of very low energy recoils is difficult in the face of background (including inelastic neutrino-induced background) we point out here two possible uses of CEvNS in higher energy beams: at higher recoil $T$, neutron distribution measurements; and at lower $T$, CEvNS as a ``standard candle'' for flux constraints.

So far the fact that the CEvNS rate is cleanly predicted in the standard model (SM) with small nuclear uncertainties at low $q$ has been exploited for beyond-the-standard-model (BSM) tests~\cite{Barranco:2005yy,Coloma:2017ncl,Liao:2017uzy,Papoulias:2017qdn,Abdullah:2018ykz,Denton:2018xmq,Billard:2018jnl,Abdullah:2022zue}.  The applications suggested in this paper depend on the SM assumption.

\label{sec:ff}%
\runin{Form factors}The form factor $F_W(q)$ is the Fourier transform of the spatial weak-charge distribution in the nucleus. In general there are separate form factors corresponding to protons and neutrons, and to vector and axial contributions to the NC weak interaction.  Axial contributions vanish for spin-zero nuclear targets and tend to be small for medium-sized nuclei because the total number of nucleons far exceeds the number of unpaired nucleons.

\begin{figure}[tb]
\includegraphics[width=\columnwidth]{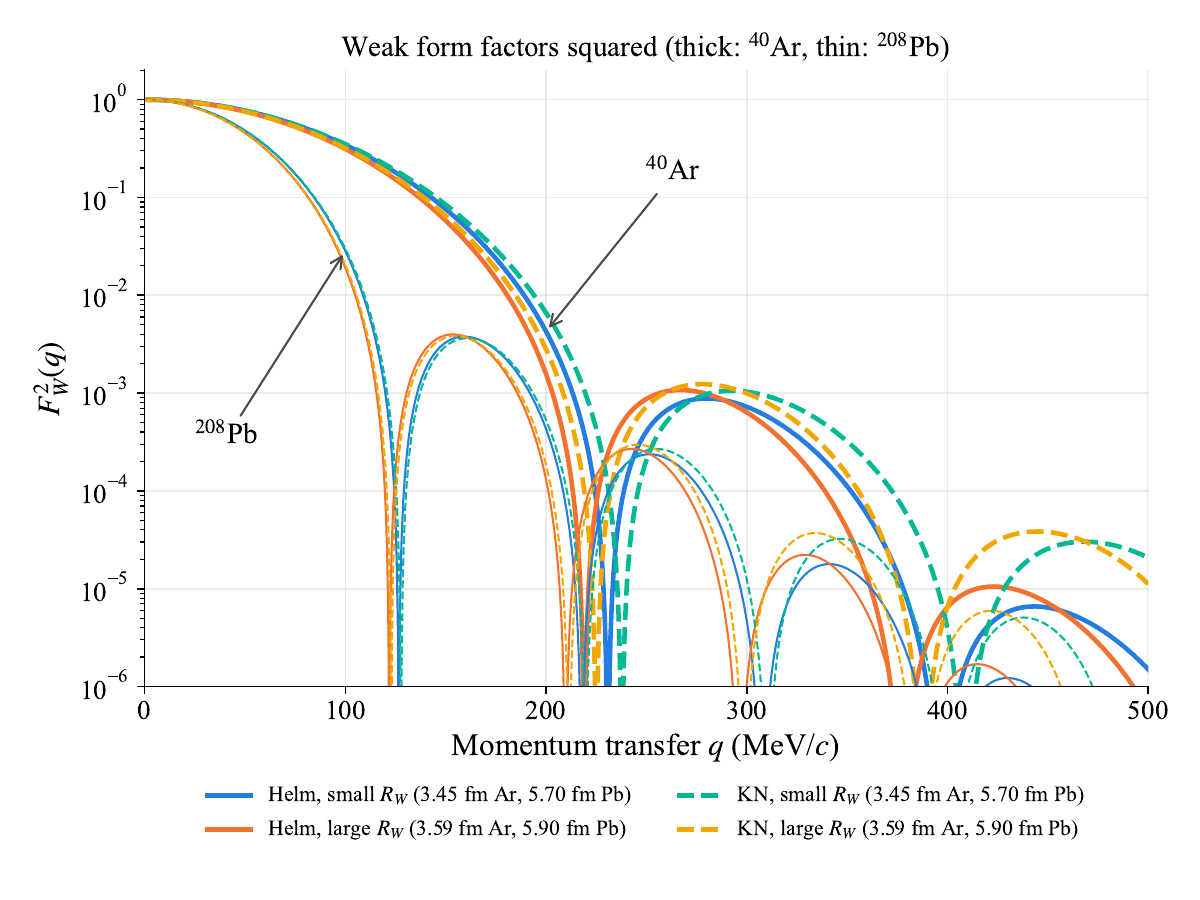}
\caption{Squared weak form factors $F_W^2(q)$, Eq.~(\ref{eq:fw}), with Helm and Klein-Nystrand point-nucleon form factors, as a function of $q$ for a large (Pb) and a small (Ar) nucleus.  Each is shown for two different values of $R_W$.  Xe falls in between Ar and Pb.}
\label{fig:ff}
\end{figure}

At low $q$ (and low $T$, since $q\sim \sqrt{2MT}$) the form factors are close to unity and the effect of nuclear uncertainties is small~\cite{AristizabalSierra:2019zmy}.  Existing $\pi$DAR CEvNS data have been used to constrain them~\cite{Cadeddu:2017etk,Cadeddu:2020lky,Coloma:2020nhf,AtzoriCorona:2023ktl}.  However at higher $T$, a diffraction-node structure shows up in the CEvNS recoil spectrum, the details of which depend on the form-factor model and its parameters~\cite{Heo:2026lof}.  See Fig.~\ref{fig:ff}.  The nodes are inaccessible for $\pi$DAR neutrino sources.  At $q\gtrsim 100$~MeV/c, the finite size of the nucleon needs to be taken into account; $F_W(q) \simeq F(q)\, G_N(q)$, where $F(q)$ is the form factor of the point-nucleon distribution and $G_N(q)$ is the single-nucleon weak form factor.  This does not affect the node positions in the recoil spectrum, but creates a smooth suppression from a few percent at $q\sim 100$~MeV/c to tens of percent at $q\sim 300$~MeV/c.

For illustration purposes, we use two form-factor models for $F(q)$: Helm~\cite{Helm:1956,Lewin:1996} and Klein-Nystrand (KN)~\cite{Klein:1999}, parameterized as:    

\begin{subequations}
\label{eq:ffs}
\begin{align}
F_\mathrm{H}(q)  &= \frac{3 j_1(qR_0)}{qR_0}\, e^{-q^2 s^2/2},
  \label{eq:helm} \\
F_\mathrm{KN}(q) &= \frac{3 j_1(qR_A)}{qR_A}\, \frac{1}{1 + q^2 a_k^2},
  \label{eq:kn} \\
\Rn^2 &= \tfrac35 R_0^2 + 3 s^2 = \tfrac35 R_A^2 + 6 a_k^2.
  \label{eq:rn_param}
\end{align}
\end{subequations}

Here $j_1$ is the spherical Bessel function of order one and $R_n$ is the rms radius of the point-neutron distribution.  $R_0$ is the Helm diffraction radius, and the surface thickness is taken as $s=0.9$~fm.  $R_A$ is the Klein-Nystrand hard-sphere radius with Yukawa smearing $a_k = 0.7$~fm.  We set $R_0$ and $R_A$ from $\Rn$ via Eq.~(\ref{eq:rn_param}), and likewise for protons from the point-proton rms radius $R_p$. Other form-factor parameterizations and numerical models can be found in Refs.~\cite{Amanik:2007ce,Patton:2012jr,Payne:2019wvy,Hoferichter:2020osn,AbdelKhaleq:2024hir,Abdullah:2022zue}.


We treat the weak-charge form factor with finite nucleon size in Eq.~\eqref{eq:xs} as:
\begin{align}
Q_W F_W(q) &= N\bigl[g_n G_E^p(q) + g_p G_E^n(q)\bigr] F_n(q) \nonumber \\
  &\quad + Z\bigl[g_p G_E^p(q) + g_n G_E^n(q)\bigr] F_p(q),
\label{eq:fw}
\end{align}
where $N$ and $Z$ are the numbers of neutrons and protons in the nucleus, respectively; $g_n$ and $g_p$ are the respective SM weak couplings per nucleon;  $F_W(0)=1$. $F_n(q)$ and $F_p(q)$ are the point-neutron and point-proton form factors, given by Eq.~(\ref{eq:ffs}) with $R_n$ and $R_p$; and $G_E^n(q)$  and $G_E^p(q)$ are the single-nucleon electric form factors, for neutrons and protons, respectively (see End Matter).

\label{sec:lbl}%
\runin{CEvNS in GeV-scale beams} Neutrino beams generated primarily by pions decaying in flight are used for oscillation experiments~\cite{Kopp:2006ky,Fields:2025fhk}.  Current and near-future examples are beams from J-PARC (T2K~\cite{T2K:2011qtm,T2K:2012bge} and Hyper-K~\cite{Hyper-Kamiokande:2018ofw}) and Fermilab (NuMI~\cite{Adamson:2015dkw}, BNB~\cite{MiniBooNE:2008hfu} and LBNF~\cite{DUNE:2020ypp}).  Energies peak in the few-hundred-MeV to few-GeV range.  We consider here as an illustrative example the LBNF/DUNE flux~\cite{DUNE:2020ypp,DUNE:2021cuw} and a location at the DUNE near detector site at 574~m~\cite{DUNE:2021tad}\footnote{We are not necessarily suggesting a siting at this location, but rather just using benchmark information there.}; however the conclusions should hold for other beams with approximate scaling by produced flux normalization (which scales approximately with protons on target, POT) and inverse distance squared.  Conclusions are insensitive to the details of the beam spectral structure because of the plateauing of the CEvNS cross section above about 200~MeV; typically less than a few percent of flux for GeV-scale beams is below that.

We take three example generic detector types: one based on liquid argon (e.g., COHERENT's COH-Ar-750~\cite{COHERENT:2022nrm,COHERENT:2020iec} or Coherent CAPTAIN-Mills~\cite{CCM:2021leg}), one based on liquid xenon (e.g., LZ~\cite{LZ:2019sgr,LZ:2026axp}, XENONnT~\cite{XENON:2024wpa}, PandaX-4T~\cite{PandaX-4T:2021bab}), and one based on Pb (e.g., RES-NOVA~\cite{Pattavina:2020cqc,RES-NOVA:2021gqp}).  For these nuclear targets, due to the small spin content of natural isotopes, we expect negligible axial contributions (zero for $^{40}$Ar).\footnote{We note possible opportunities to study axial effects with high-energy beams, as these effects increase at high $q$ and may be non-negligible for some nuclei.} We assume simple resolution and detection efficiencies as a function of true recoil energy (see End Matter).
There are many other possibilities for detectors sensitive to recoil energies up to a few hundreds of keVr (keV nuclear recoil).\footnote{Existing detectors for DUNE~\cite{DUNE:2021tad}, T2K~\cite{T2K:2011qtm}, NOvA~\cite{NOvA:2007rmc} or SBN~\cite{MicroBooNE:2015bmn,SBND:2025lha,ICARUS:2023gpo} have not been designed for the low thresholds required here.} We do expect results to be sensitive to the detector assumptions. However, the most challenging experimental issues are backgrounds, which we comment on below.

\begin{figure*}[tb]
\includegraphics[width=\textwidth]{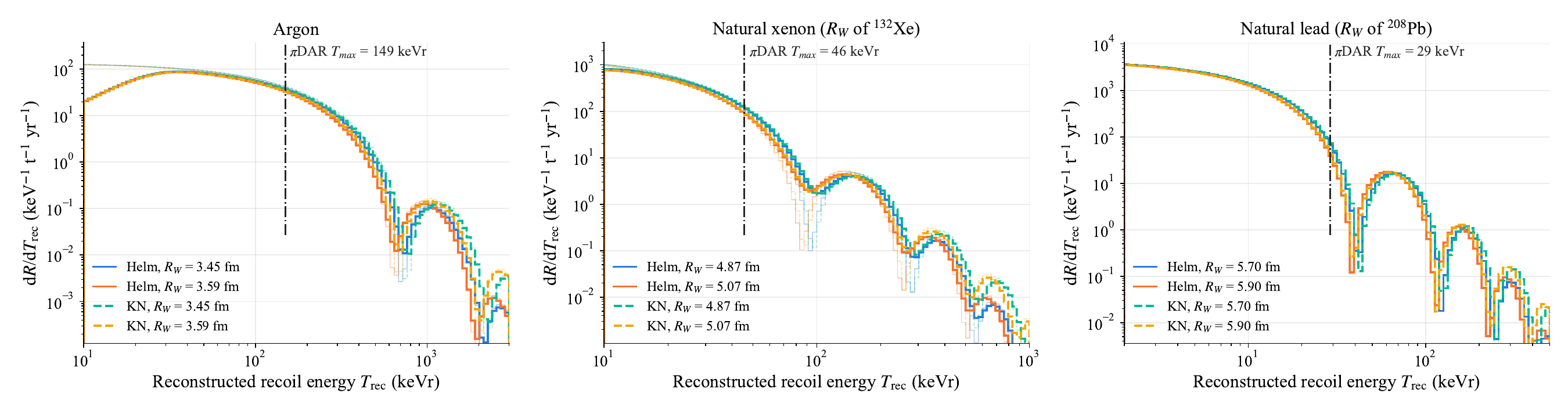}
\caption{Predicted CEvNS recoil spectra for Ar, Xe and Pb with (thick) and without (faint) nominal detection assumptions, for the same form factors as in Fig.~\ref{fig:ff}.}
\label{fig:spectra}
\end{figure*}

The expected spectra, with no background, are given by
\begin{multline}
\frac{\dd N}{\dd\Trec}
  = N_\mathrm{POT} \sum_i n_i \int \! \dd T\; \epsilon(T)\, G\bigl(\Trec - T;\, \sigma(T)\bigr) \\
    \times \int_{\Emin(T)} \! \dd\Enu\; \phi(\Enu)\, \frac{\dd\sigma_i}{\dd T}(\Enu, T)
\label{eq:dNdT}
\end{multline}

where $n_i$ is the number of targets per isotope $i$, $N_\mathrm{POT}$ is the number of POT; $\phi(\Enu)$ is the neutrino flux per unit area at the detector per POT, summed over flavors; $\dd\sigma_i/\dd T$ is the cross section of Eq.~(\ref{eq:xs}) for isotope $i$; $\Emin(T) = \bigl(T + \sqrt{T^2 + 2M_iT}\bigr)/2$ is the minimum neutrino energy for recoil energy $T$ on an isotope of mass $M_i$; $\Trec$ is the reconstructed recoil energy, $\epsilon(T)$ is the detection efficiency, and $G$ is a Gaussian resolution with width $\sigma(T)$. We assume $1.1\times10^{21}$~POT per year in neutrino mode; an exposure of 1~t$\cdot$yr corresponds to one ton of target for one such year. The recoil spectra are shown in Fig.~\ref{fig:spectra}.  Counts for the full recoil spectrum and for thresholds that exceed the $\pi$DAR flux maximum recoil energy are given in Table~\ref{tab:counts}.  

\begin{table}[tb]
\caption{Expected detected counts for the three detector materials per ton-year ($1.1\times10^{21}$~POT, neutrino mode, 574~m) for the three nominal detector assumptions, for the full spectrum and for recoil energies above the maximum for $\pi$DAR neutrinos.  $R_W$ values correspond to isotopes $^{40}$Ar, $^{132}$Xe and $^{208}$Pb.  $R_n$ is expected to scale as $\sim A^{1/3}$. }
\label{tab:counts}
\begin{ruledtabular}
\begin{tabular}{lccrrrr}
 & & & \multicolumn{4}{c}{Events per t$\cdot$yr} \\ \cline{4-7}
 & $R_W$ (fm) & $\Trec$ (keVr) & \multicolumn{2}{c}{Helm} & \multicolumn{2}{c}{KN} \\
Target & small, large & & small & large & small & large \\ \hline
Ar & 3.45, 3.59 & 10--3000 & 12\,500 & 11\,400 & 12\,900 & 11\,700 \\
   &            & 149--3000 & 3\,990 & 3\,250 & 4\,350 & 3\,530 \\
Xe & 4.87, 5.07 & 10--1000 & 16\,200 & 14\,200 & 16\,500 & 14\,400 \\
   &            & 46--1000 & 1\,970 & 1\,470 & 2\,100 & 1\,570 \\
Pb & 5.70, 5.90 & 2--500   & 29\,400 & 27\,000 & 29\,700 & 27\,200 \\
   &            & 29--500  & 921 & 785 & 961 & 808 \\
\end{tabular}
\end{ruledtabular}
\end{table}

\label{sec:rn}%
\runin{Neutron radius}We now consider the potential to discriminate form-factor models and neutron radius~\cite{Heo:2026lof}.  The neutron radius, and the neutron ``skin,'' are interesting nuclear observables, measured so far using the weak interaction from parity-violating electron scattering~\cite{Horowitz:1999fk,PREX:2021umo,CREX:2022kgg,Corona:2021yfd,Cadeddu:2024baq} and with connections to neutron-star astrophysics~\cite{Horowitz:2000xj,Reed:2021nqk,Thiel:2019tkm,Mammei:2023kdf}.  Mild tensions exist~\cite{Reinhard:2022inh,Mammei:2023kdf}.


The weak radius $R_W$ is the rms radius of the weak-charge distribution; from the small-$q$ expansion we have $F_W(q) \simeq 1 - q^2 R_W^2/6$~\cite{Horowitz:2012tj}, and

\begin{align}
Q_W \RW^2 &= N\bigl[g_n(\Rn^2 + \rEp^2) + g_p\rEnsq\bigr] \nonumber \\
&\quad + Z\bigl[g_p(R_p^2 + \rEp^2) + g_n\rEnsq\bigr],
  \label{eq:rw}
\end{align}
where $\rEp$ is the charge radius of the free proton and $\rEnsq$ is the mean-square charge radius of the free neutron (see End Matter).

\begin{figure*}[tb]
\includegraphics[width=\textwidth]{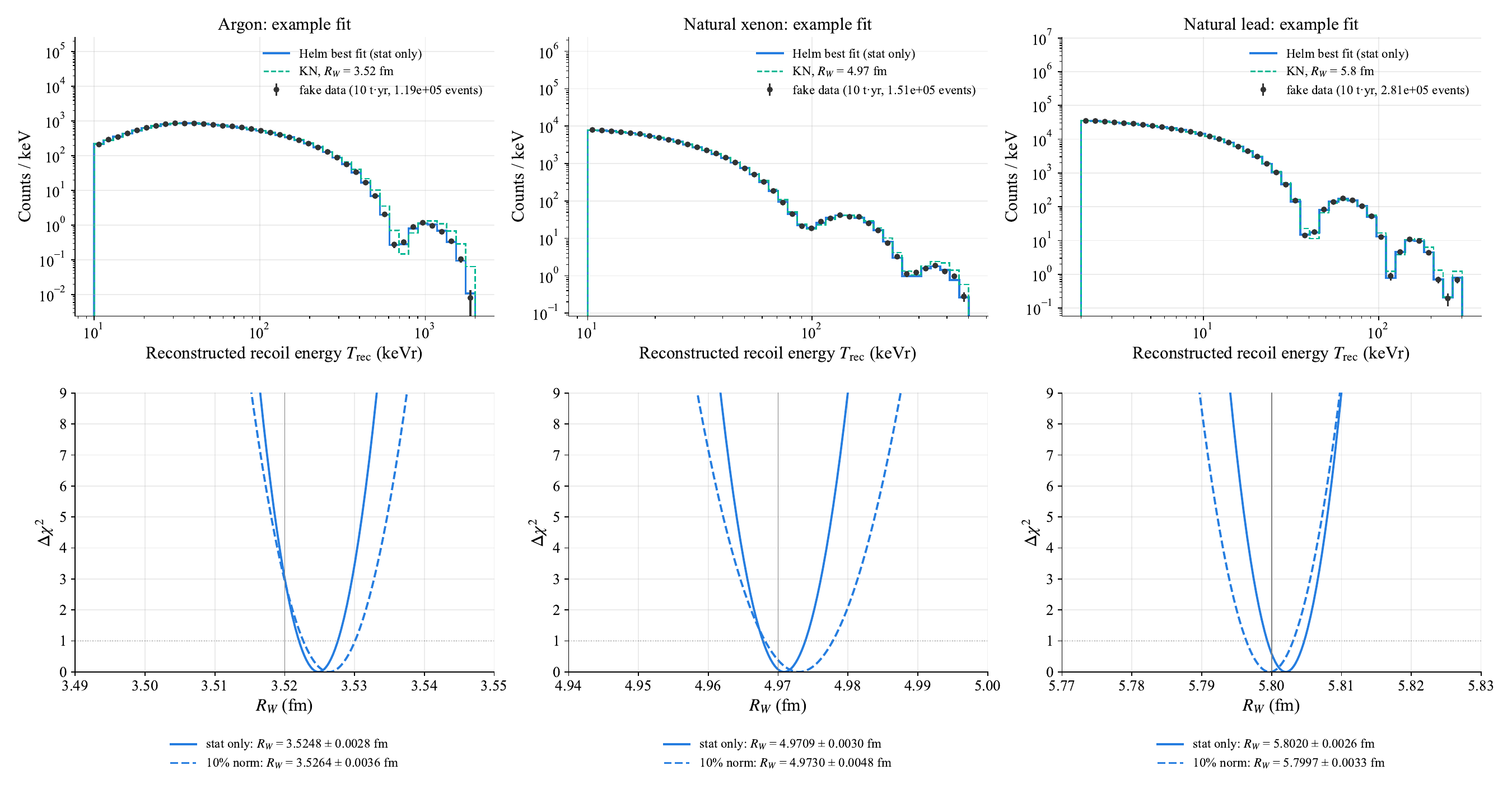}
\caption{Example $R_W$ fits for the three detector examples for a 10 t$\cdot$yr assumed exposure, for a single Poisson draw, with Helm form-factor assumption.  Statistical and 10\% normalization uncertainty are assumed.  The KN form factor is also shown.}
\label{fig:rnfit}
\end{figure*}

\begin{figure*}[tb]
\includegraphics[width=\textwidth]{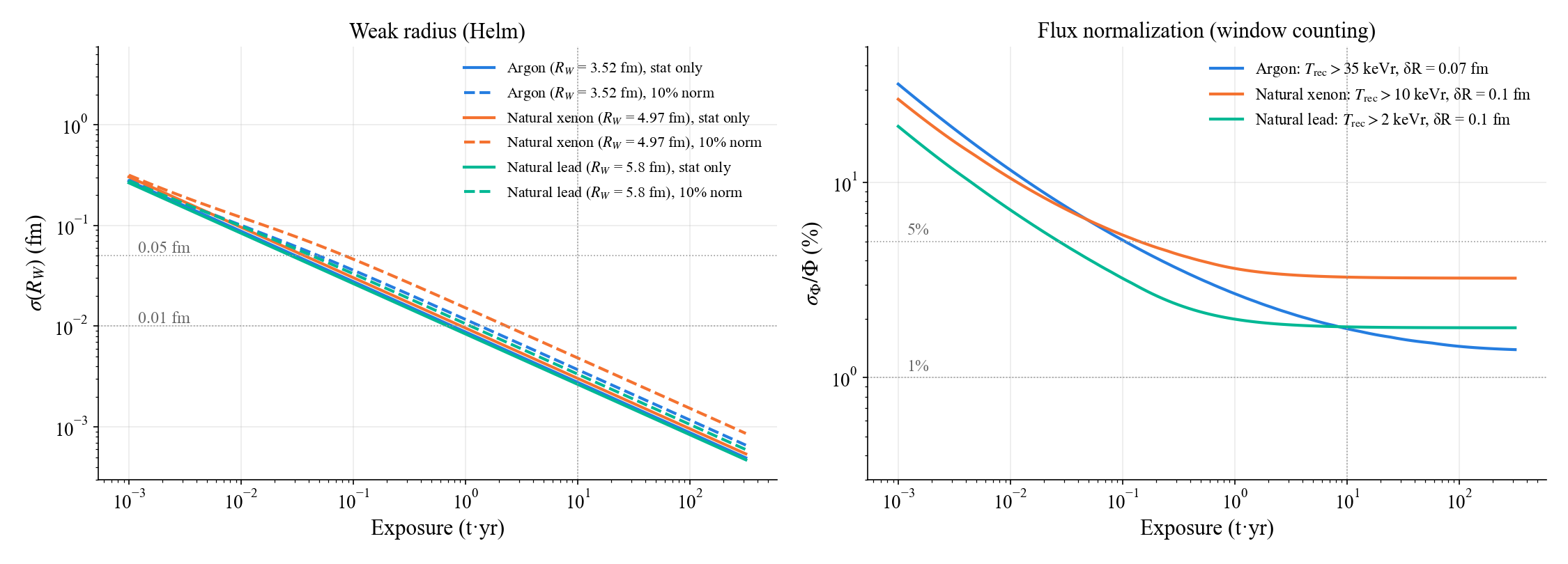}
\caption{Left: Projected weak radius uncertainty as a function of exposure for the three detector scenarios, for Asimov dataset and with statistical-only and 10\% normalization uncertainty assumptions.  Right: projected flux normalization fractional uncertainty as a function of exposure for the three detector scenarios. }
\label{fig:results}
\end{figure*}

We perform simple chi-squared fits to estimate the sensitivity (see End Matter).
The results are shown in Figs.~\ref{fig:rnfit} and \ref{fig:results} for our example detector scenarios.

With no background (very likely a poor assumption), we find that statistical uncertainties on $R_W$ can potentially improve on existing precision, e.g., the weak radius $5.800\pm 0.075$~fm for $^{208}$Pb from PREX~\cite{PREX:2021umo}.  Figure~\ref{fig:results} summarizes these projections as a function of exposure.  For argon and xenon, especially, data above the $\pi$DAR maximum are important (see End Matter). Note that the $R_W$ precision computed here assumes that the form-factor shape is known.  We compute a significant bias of 
0.03--0.07~fm at 10~t$\cdot$yr exposure from using the wrong form-factor shape.  However, the KN vs. Helm differences evident in the plots suggest that model-form uncertainties can be reduced from the data themselves.

\label{sec:flux}%
\runin{Flux normalization}The primary sensitivity to nuclear-structure parameters comes from the high-$T$ tail of the recoil spectrum.  Another potentially interesting application of CEvNS in high-energy beams is as a ``standard candle'' for flux normalization under the assumption of SM CEvNS, making use of the dominant low-$q$ part of the spectrum, for which cross section uncertainties are at the sub-percent level.  Unlike other proposals to use interactions with well-known cross sections for flux constraints~\cite{Marshall:2019vdy,Jung:2025coh,COHERENT:2021xhx}, the CEvNS cross section is nearly independent of energy for $\Enu$ greater than about 200~MeV.\footnote{Ref.~\cite{Newstead:2020fie} proposes to use CEvNS for atmospheric neutrino flux constraints.}  CEvNS therefore cannot be used for beam spectral constraints; nor, due to its NC nature, for flavor content, which are both desirable for oscillation experiments.  Nevertheless, event counting in a relevant recoil window $[\Tlo,\Thi]$ can provide an all-flavor normalization constraint.    We estimate flux normalization uncertainty simply as 
\begin{equation}
\frac{\sigma_\Phi}{\Phi} = \biggl[\frac{1}{N(\Tlo,\Thi)} + \delta_\mathrm{FF}^2(\Tlo,\Thi)\biggr]^{1/2}.
\label{eq:candle}
\end{equation}
where $\Phi$ is the total all-flavor flux, $N(\Tlo,\Thi)$ is the number of detected events in the window, and $\delta_\mathrm{FF}$ is the fractional form-factor uncertainty on the window rate (see End Matter).  See Fig.~\ref{fig:results}. Constraints better than current typical beam uncertainties, $\sim$8\% on the absolute flux normalization for DUNE~\cite{DUNE:2020jqi,Marshall:2019vdy} and $\sim$5--8\% near the flux peak for T2K~\cite{T2K:2023smv,T2K:2023mcm}, are in principle possible.  A full-recoil-window fit gives similar or better results.  We note that detector systematics could be important and potentially limiting.

\label{sec:backgrounds}%
\runin{Backgrounds}The primary challenge for CEvNS measurements at
high-energy beams will be backgrounds.  Backgrounds depend on detector
type and deployment details.  An advantage of a pulsed-beam setup is
that not only can steady-state background (e.g., cosmogenics and
intrinsic or ambient radioactivity) be reduced according to the duty
factor of the beam, but it can be understood by measurements
off-beam-pulse, such that only the square root of it need be
defeated.\footnote{Slower time-response detectors, such as
calorimeters, may be at a disadvantage.}  For above-ground or
near-surface siting, residual cosmic rays can be mitigated, as usual,
with veto and shielding; other residual radiological backgrounds can
be mitigated with shielding and purification.  The most pernicious
backgrounds will be those associated with the beam (including
potentially pile-up for near-beam locations). These include neutrons
and other particles directly associated with the beam.  Shielding and
dedicated understanding of them can help. Because for $\Enu \gtrsim
100$~MeV, the cross sections for inelastics exceed CEvNS
cross sections, neutrinos (which cannot be shielded) may create
significant background sources, both in the surrounding materials and
in the detector itself.  As an example, for the LBNF beam, about
2$\times 10^6$ inelastic events per t$\cdot$yr are expected in argon,
about two orders of magnitude more than the total CEvNS rate.  While most inelastics
result in observable energies at much higher scales than CEvNS,
$\lesssim E_\nu$, and often have distinctive signatures allowing
rejection in energy and/or time, there may still be energy
depositions, e.g., from neutrons or recoils from neutrino-induced
nucleon knockouts, that fake nuclear recoils in the regions of
interest for both form-factor and flux-constraint applications.  Although
we chose as an example the DUNE near detector location, a site more
distant and/or off-axis from a beam, where backgrounds might be low,
could still have sufficient statistics for a feasible measurement.

\label{sec:discussion}%
\runin{Summary}
While experimental CEvNS studies have primarily focused on neutrino sources in the energy regime for which coherence is high and form-factor suppression is low, we point out that the cross section for high energy neutrinos saturates rather than vanishes.  Substantial numbers of CEvNS recoils with energies up to a few hundreds of keV will be produced in neutrino detectors irradiated by GeV-scale beams.  This regime also generates recoil spectral patterns that manifest diffraction nodes, with structure that illuminates neutron distributions in the target nuclei. Heo et al.~\cite{Heo:2026lof} have proposed nuclear-structure studies for kaon-decay-at-rest flux; here we point out that such studies are possible with broad-band neutrino beams. Furthermore, under the SM assumption, the lower-$q$ part of the recoil distribution can in principle provide all-flavor beam flux normalization constraints.  For both cases, we have estimated some ``best-case'' sensitivities as a function of exposure.
We note that BSM signatures may also be present and represent both a disambiguation challenge for the physics applications described here and an opportunity; we leave potential consideration for future study.

While detection of recoils is clearly feasible with current technology, measurement of CEvNS for GeV-scale neutrinos comes with particular experimental challenges, with the most difficult being suppression of beam-related backgrounds, including neutrinos.  Such backgrounds will be dependent on the particular experimental setup.  Further studies of specific scenarios will help to establish practical feasibility of this concept.

\runin{Acknowledgments}
The author's research is supported by the Department of Energy and the National Science Foundation.

\runin{AI use disclosure}Claude (Anthropic), primarily Opus 5.5, was used for assistance in coding, plot generation, fact and error checking, reference searches and synthesis, and feedback.  AI code output was checked by the author.  Concepts and text content are the author's own.


\bibliography{lblcevns}

\section*{End Matter}
\label{app:response}

Code is available at \url{https://github.com/schol/lblcevns/}.

\setcounter{equation}{0}\renewcommand{\theequation}{A\arabic{equation}}%
\runin{Detector response} For nominal detector assumptions, we model the energy resolution and detection efficiency as functions of true recoil energy $T$ (in keVr),
\begin{align}
\sigma(T) &= \sqrt{c^2 + a^2 T},
\label{eq:response} \\
\epsilon(T) &= \frac{\epsilon_0}{2}\biggl[1 + \operatorname{erf}\biggl(\frac{T - T_0}{\sqrt{2}\, w}\biggr)\biggr],
\label{eq:efficiency}
\end{align}
where $a$ and $c$ are the stochastic and constant resolution terms, $\epsilon_0$ is the plateau efficiency, $T_0$ is the energy at which the efficiency is half its plateau value, and $w$ is the turn-on width. The parameters are given in Table~\ref{tab:response}. For argon we assume scintillation-only light collection of $\sim$0.5~photoelectrons/keVr (in between CENNS-10~\cite{COHERENT:2020iec} and CCM~\cite{CCM:2021leg} response); for xenon we follow the LZ nuclear-recoil resolution and efficiency~\cite{LZ:2026axp}, extended without an upper energy cutoff; for Pb we take the RES-NOVA energy-independent resolution of 0.2~keV and 1~keV threshold~\cite{Pattavina:2020cqc,RES-NOVA:2021gqp}.

\begin{table}[H]
\caption{Detector-response parameters of Eqs.~(\ref{eq:response}) and (\ref{eq:efficiency}).}
\label{tab:response}
\begin{ruledtabular}
\begin{tabular}{lccccc}
Target & $a$ (keV$^{1/2}$) & $c$ (keV) & $\epsilon_0$ & $T_0$ (keVr) & $w$ (keVr) \\ \hline
Ar & 1.41 & 0   & 0.90 & 19.1 & 6.3 \\
Xe & 1.46 & 0   & 0.96 & 5.3  & 2.0 \\
Pb & 0    & 0.2 & 1.0  & 1.0  & 0.2 \\
\end{tabular}
\end{ruledtabular}
\end{table}

\runin{Weak form factor}The single-nucleon electric form factors in Eq.~(\ref{eq:fw}) and the point-proton radius are (with $\hbar = c = 1$)
\begin{align}
G_E^p(q) &= \biggl(1 + \frac{q^2}{\Lambda^2}\biggr)^{-2}, \qquad \Lambda^2 = \frac{12}{\rEp^2},
\label{eq:gep} \\
G_E^n(q) &= \frac{A_G\, \tau}{1 + B_G\, \tau}\, G_E^p(q), \qquad \tau = \frac{q^2}{4M_N^2},
\label{eq:gen} \\
R_p^2 &= R_\mathrm{ch}^2 - \rEp^2 - \frac{N}{Z}\rEnsq - \frac{3}{4M_N^2}.
\label{eq:rp}
\end{align}
Equation~(\ref{eq:gep}) is a dipole whose slope at $q=0$ reproduces the proton charge radius $\rEp = 0.84075$~fm~\cite{CODATA:2022}, giving $\Lambda^2 = 0.661$~GeV$^2$. Equation~(\ref{eq:gen}) is the Galster form~\cite{Galster:1971kv}, with $B_G = 5.6$ and $A_G = 1.74$ fixed by the neutron mean-square charge radius $\rEnsq = -0.1155$~fm$^2$~\cite{ParticleDataGroup:2024cfk}; $M_N = 0.939$~GeV is the nucleon mass. In Eq.~(\ref{eq:rp}), $R_\mathrm{ch}$ is the measured nuclear charge radius~\cite{Angeli:2013epw}, and the last term is the Darwin-Foldy correction ($0.033$~fm$^2$). Strange-quark and spin-orbit contributions are neglected. The weak couplings include radiative corrections and have a slight dependence on neutrino flavor through the neutrino charge radius: $g_n = 1.0233$ and $g_p = -0.0766$ ($\nu_e$, $\bar\nu_e$) or $-0.0601$ ($\nu_\mu$, $\bar\nu_\mu$)~\cite{Erler:2013xha,Tomalak:2020zfh,Abdullah:2022zue}; $R_W$ is given for the $\nu_\mu$ couplings.

\begin{table}[H]
\caption{Radii (fm) of the reference isotopes: charge radius $R_\mathrm{ch}$~\cite{Angeli:2013epw}, point-proton radius $R_p$ from Eq.~(\ref{eq:rp}), the three weak radii $R_W$ used, and the neutron skin $R_n - R_p$ at the true $R_W$.  The small and large values are used for the spread.}
\label{tab:radii}
\begin{ruledtabular}
\begin{tabular}{lcccccc}
 & & & \multicolumn{3}{c}{$R_W$} & \\ \cline{4-6}
Target & $R_\mathrm{ch}$ & $R_p$ & small & true & large & $R_n - R_p$ \\ \hline
$^{40}$Ar  & 3.427 & 3.339 & 3.45 & 3.52 & 3.59 & 0.088 \\
$^{132}$Xe & 4.786 & 4.726 & 4.87 & 4.97 & 5.07 & 0.173 \\
$^{208}$Pb & 5.501 & 5.450 & 5.70 & 5.80 & 5.90 & 0.284 \\
\end{tabular}
\end{ruledtabular}
\end{table}

\runin{Fit procedure}The chi-square is the Poisson likelihood ratio, with nuisance parameters profiled,
\begin{align}
\chi^2(\RW) &= \min_{\boldsymbol{\theta}} \Bigl\{ 2\sum_j \Bigl[\mu_j(\boldsymbol{\theta}) - d_j + d_j \ln\frac{d_j}{\mu_j(\boldsymbol{\theta})}\Bigr] \nonumber \\
  &\qquad\qquad + \sum_k \theta_k^2 \Bigr\},
  \label{eq:chi2} \\
\mu_j(\boldsymbol{\theta}) &= \mu_j + \sum_k \theta_k\, a_{k,j},
  \qquad a_{k,j} = \frac{\partial \mu_j}{\partial s_k},
  \label{eq:cov}
\end{align}
where $d_j$ and $\mu_j$ are the fake data and predicted counts in reconstructed-energy bins $j$ (the logarithmic term is zero for $d_j=0$), $\theta_k$ is the shift of uncertainty parameter $s_k$ in units of its 1$\sigma$ uncertainty, and $\mathbf{a}_k$ is the shift in predicted counts for a 1$\sigma$ shift of $s_k$ (here only the flux normalization).
The predicted error on $R_W$ is given by
\begin{equation}
\sigma^{-2}(\RW) = \mathbf{J}^{\top} \mathbf{C}^{-1} \mathbf{J},
\qquad J_j = \frac{\partial \mu_j}{\partial \RW},
\label{eq:fisher}
\end{equation}
where $\mathbf{C} = \operatorname{diag}(\boldsymbol{\mu}) + \sum_k \mathbf{a}_k \mathbf{a}_k^{\!\top}$ is the covariance matrix and $\mathbf{J}$ is evaluated at the true $\RW$.

\runin{Information from recoils above the $\pi$DAR endpoint}
The $\pi$DAR $\Tmax$ values are, for maximum energy $\Enu = 52.8$~MeV: 149, 46, 29~keVr for Ar, Xe, Pb, respectively.  In the recoil spectra, the first nodes of $F_W$ are at 678, 89, 40~keVr, respectively.  To get an idea of which recoil regions are most important for the $R_W$ fits, we compute per-bin information from Eq.~(\ref{eq:fisher}): $J_j^2/\mu_j$ (normalization known); $(J_j - c\,\mu_j)^2/\mu_j$, $c = \sum_j J_j / \sum_j \mu_j$ (normalization free); 10~t$\cdot$yr, Helm, true $\RW$.
Table~\ref{tab:info} shows results.  The fraction of information above $\Tmax$, normalization free, is: Ar 84\%, Xe 76\%, Pb 61\%. For argon, the fit is dominated by the downturn toward the first node (59\%).  For Pb, about half of the information comes  from the first node and beyond.  Note that these are computed for beam, rather than $\pi$DAR spectra.

\begin{table}[H]
\caption{Fraction (\%) of the $\RW$ information by recoil region, normalization free (normalization known in parentheses). 10~t$\cdot$yr, Helm, true $\RW$.}
\label{tab:info}
\begin{ruledtabular}
\begin{tabular}{lccc}
Region & Ar & Xe & Pb \\ \hline
$T < \Tmax$                         & 16 (10) & 24 (47) & 39 (58) \\
$\Tmax$ to $0.8\,T_\mathrm{node}$   & 59 (75) & 36 (35) & 8 (7)   \\
$T_\mathrm{node}\,\pm 25\%$         & 20 (12) & 20 (11) & 29 (19) \\
$T > 1.25\,T_\mathrm{node}$         & 6 (3)   & 20 (8)  & 24 (16) \\
\end{tabular}
\end{ruledtabular}
\end{table}

\runin{Flux normalization assumptions}In Eq.~(\ref{eq:candle}), $\delta_\mathrm{FF}$ is the fractional half-spread of the window rate over the Helm and KN form factors, with $\RW$ varied by $\pm\delta R$ about its true value ($\delta R = 0.07$, 0.10 and 0.10~fm for Ar, Xe and Pb, the small and large values of Table~\ref{tab:radii}). The value of $\Tlo$ is chosen where the efficiency reaches 98\% of its plateau, and $\Thi$ is chosen to minimize $\sigma_\Phi/\Phi$ at each exposure (Table~\ref{tab:window}).
\begin{table}[H]
\caption{Window counting at three exposures: $\Tlo$, optimal $\Thi$, detected window events, $\delta_\mathrm{FF}$ and $\sigma_\Phi/\Phi$ (Helm, true $\RW$).}
\label{tab:window}
\begin{ruledtabular}
\begin{tabular}{lcccrcc}
Target & $\Tlo$ & Exposure & $\Thi$ & Events & $\delta_\mathrm{FF}$ & $\sigma_\Phi/\Phi$ \\
 & (keVr) & (t$\cdot$yr) & (keVr) & & (\%) & (\%) \\ \hline
Ar & 35 & 0.1 & 130 & 599 & 3.0 & 5.1 \\
 &  & 1 & 75 & 3\,097 & 2.0 & 2.7 \\
 &  & 10 & 49 & 11\,914 & 1.5 & 1.8 \\
Xe & 10 & 0.1 & 22 & 763 & 4.0 & 5.4 \\
 &  & 1 & 15 & 3\,695 & 3.2 & 3.6 \\
 &  & 10 & 15 & 36\,949 & 3.2 & 3.3 \\
Pb & 2 & 0.1 & 8 & 1\,547 & 2.0 & 3.2 \\
 &  & 1 & 7 & 13\,598 & 1.8 & 2.0 \\
 &  & 10 & 7 & 135\,984 & 1.8 & 1.8 \\
\end{tabular}
\end{ruledtabular}
\end{table}

\end{document}